\documentclass[fleqn,usenatbib]{mnras}

\RequirePackage{CJKutf8}
\usepackage{newtxtext,newtxmath}

\usepackage[T1]{fontenc}
\usepackage{xcolor}

\DeclareRobustCommand{\VAN}[3]{#2}
\let\VANthebibliography\thebibliography
\def\thebibliography{\DeclareRobustCommand{\VAN}[3]{##3}\VANthebibliography}

\usepackage{graphicx}	
\usepackage{amsmath}	
\usepackage[dvipsnames]{xcolor}

\title[3D Model Spectra of Metal-Polluted White Dwarfs]{3D Model Spectra of White Dwarfs Accreting Planetary Debris}

\author[W Chen et al.]{Wenjun Chen,$^{1}$\thanks{E-mail: Wenjun.Chen.4@warwick.ac.uk}
Pier-Emmanuel Tremblay,$^{1}$
Detlev Koester,$^{2}$
Antoine Bédard,$^{1}$
\newauthor
Tim Cunningham,$^{3}$
Fabio Riva,$^{4}$
and Bernd Freytag$^{5}$
\\
$^{1}$Department of Physics, University of Warwick, Coventry, CV4 7AL, United Kingdom\\
$^{2}$Institut für Theoretische Physik und Astrophysik, University of Kiel, D-24098 Kiel, Germany\\
$^{3}$Center for Astrophysics, Harvard \& Smithsonian, 60 Garden Street, Cambridge, MA 02138, USA\\
$^{4}$Istituto ricerche solari Aldo e Cele Daccò (IRSOL), Faculty of Informatics, Università della Svizzera italiana (USI), 6605 Locarno, Switzerland\\
$^{5}$Theoretical Astrophysics, Department of Physics and Astronomy, Uppsala University, Box 516, SE-751 20 Uppsala, Sweden
}

\date{Accepted XXX. Received YYY; in original form ZZZ}

\pubyear{\the\year{}}

\begin{document}
\label{firstpage}
\pagerange{\pageref{firstpage}--\pageref{lastpage}}
\maketitle

\begin{abstract}
Metal-polluted white dwarf atmospheres enable the inference of the bulk chemical composition of rocky exoplanetary debris. However, current studies using one dimensional (1D) model atmospheres based on the mixing-length theory may not accurately reproduce the detailed line profiles of accreted metals, due to their simplified treatment of convection. In this work, we present the first investigation of metal line formation in these atmospheres using three dimensional (3D) radiation-hydrodynamics simulations with CO$^5$BOLD. We model two hydrogen-atmosphere white dwarfs: G29-38 and GD\,56, and one helium-atmosphere white dwarf: GD\,424, all with convective atmospheres and effective temperatures ranging 11\,500-16\,500\,K. By comparing the mean 3D spectra from horizontally averaged 3D structures to 1D spectra, we quantify the impact of 3D atmospheric structure on measured metal abundances, demonstrating its moderate importance for accurate spectroscopic analyses. We also consider non-local thermodynamic equilibrium effects on metal line formation in these white dwarfs, finding the effects to be small.
\end{abstract}




\section{Introduction}
Studying the bulk chemical composition of rocky exoplanets has been challenging, as their interiors cannot be directly probed through conventional observational techniques. Transit, radial velocity and direct imaging observations are primarily sensitive to atmospheric composition and bulk planetary density \citep{Mayor2024}. An alternative method is provided by the late stages of planetary system evolution, when host stars evolve into white dwarfs. During this phase, remnant planetary bodies can be tidally disrupted and subsequently accreted onto the white dwarf surface \citep{Jura2003,Zuckerman2007}.

White dwarf atmospheres are typically composed almost entirely of hydrogen and/or helium. They are expected to be free of heavy elements due to rapid gravitational settling \citep{Schatzman1948,Fontaine1979}. Consequently, except in sufficiently hot white dwarfs where radiative levitation can support metals, the detection of heavy elements in white dwarf spectra indicates ongoing or recent accretion of planetary debris. As a result, metal-polluted white dwarfs provide a unique method by which to infer the bulk composition of rocky exoplanetary material.

The determination of elemental abundances in these systems relies on the accurate modelling of spectral line formation with detailed atmosphere structures. Traditionally, stellar atmospheres are described using the 1D mixing-length theory (MLT), in which convective energy transport is described using idealised rising and sinking fluid bubbles \citep{Bohm-Vitense1958ZA.....46..108B}. While computationally efficient, this approach makes use of free parameters and neglects the inherently 3D nature of convective flows, including velocity fields and horizontal temperature inhomogeneities, which manifest as visible granules at the surface.

In realistic stellar atmospheres, convection produces spatial and temporal fluctuations that significantly affect the thermodynamic structure. These differences alter the formation of spectral lines, leading to changes in both line strengths and profiles. 3D radiation-hydrodynamics (RHD) simulations have demonstrated that 1D MLT models fail to reproduce detailed line shapes in various stellar contexts \citep{Ludwig1999,Asplund2000A&A...359..729A, 2000A&A...359..743A}. As a consequence, the use of 1D models may introduce systematic biases in the inferred abundances of accreted material, thereby affecting our interpretation of rocky exoplanetary compositions.

Local thermodynamic equilibrium (LTE) assumptions do not stand in the atmospheres of hot white dwarfs due to the intense radiation field \citep{Wesemael1980,Werner1996}. In addition, owing to the low densities of the upper atmospheres of white dwarf stars, where strong hydrogen, helium or metal lines are formed, non-local thermodynamic equilibrium (NLTE) can become significant in these layers even at low effective temperatures ($T_{\rm eff}$) \citep{Koester1988ApJ...332..910K,Koester1998A&A...338..612K,Napiwotzki2020,Kilic2021MNRAS.502.4972K}, further affecting spectral line formation. Previous studies of metal-poor FGK stars with 3D RHD simulations have shown that 3D NLTE effects can introduce large metal abundance corrections \citep{Sbordone2010,Bergemann2012,Bergemann2019,Lagae2025}. While NLTE effects are expected to be roughly inversely proportional to $\log g$ \citep[see e.g.][]{Lagae2025}, they have never been studied for metal lines in convective white dwarfs. 

Now, we are entering an era of rapidly increasing observational white dwarf data thanks to the identification of 360\,000 high-probability white dwarf candidates by the \textit{Gaia} mission \citep{GentileFusillo2021}. Large surveys such as the Sloan Digital Sky Survey (SDSS), the Large Sky Area Multi-Object Fiber Spectroscopic Telescope (LAMOST) and the Dark Energy Spectroscopic Instrument (DESI) have already provided tens of thousands of white dwarf spectra \citep{Kepler2015MNRAS.446.4078K,Tan2023,Manser2024MNRAS.535..254M,Crumpler2025,Munday2026,Kilic2026arXiv260625377K}. These facilities, in addition to the 4-metre Multi-Object Spectroscopic Telescope \citep[4MOST;][]{DeJong2019} and the WHT Enhanced Area Velocity Explorer \citep[WEAVE;][]{Jin2024}, will continue to increase both the volume and quality of white dwarf spectroscopic observations, including tens of thousands of metal-polluted white dwarfs \citep{Raddi2025}. This rapid expansion of spectroscopic datasets enables population-level studies of metal-enriched white dwarfs with unprecedented statistical precision. As statistical uncertainties decrease, systematic uncertainties in atmospheric modelling become increasingly important. Even small systematic offsets in derived metal abundances may bias the inferred abundance distributions and trends across large samples, motivating the utilisation of more physically realistic white dwarf models.

The first application of 3D RHD simulations to metal-polluted white dwarfs was presented by \citet{Cukanovaite2019MLTHe}, who considered helium-rich atmospheres with effective temperatures $T_\mathrm{eff}\approx14\,000\ \mathrm{K}$ and $T_\mathrm{eff}\approx20\,000\ \mathrm{K}$, demonstrating that such simulations had reached the level of maturity and speed required for practical applications. Nevertheless, abundance analyses of white dwarfs with metal lines have continued to rely predominantly on 1D MLT models, despite advanced statistical analyses requiring abundance accuracies at the $\approx 0.2$\,dex level \citep{Buchan2024,Trierweiler2025}.

\citet{Buchan2025} studied the impact of stellar physics on exo\-geo\-logical inferences from white dwarf pollutants, including the effect of 3D convective overshoot \citep{Kupka2018,Cunningham2019} on elemental diffusion timescales, which directly affect the conversion of atmospheric abundance ratios into parent-body compositions. However, these comparisons still relied on spectroscopically derived $T_{\rm eff}$, $\log g$, and metal abundances obtained from the literature using 1D MLT model atmospheres.

In this work, we investigate the impact of 3D convection and NLTE effects on the formation of metal lines in convective white dwarf atmospheres. By comparing 3D RHD models simulated with CO$^5$BOLD \citep{Freytag2012} with traditional 1D MLT models, we quantify the resulting differences in inferred abundances and assess their implications for determining the composition of accreted rocky planetary material.

This paper is organised as follows: In Section~\ref{sec:3D Model of Atmospheres}, we describe the set up of our 3D model atmosphere simulations. In Section~\ref{sec:3D Model Corrections to 1D Model Abundance}, we compare the equivalent widths of metal lines in synthetic spectra computed from 3D simulations with those obtained using 1D MLT convection models. In Section~\ref{sec:discussion}, we discuss the impact of 3D and NLTE effects on metal abundance analyses in white dwarfs. Finally, we present our conclusions in Section~\ref{sec: Conclusion}.

\section{3D Model Atmospheres}\label{sec:3D Model of Atmospheres}

\begin{table}
    \centering
    \caption{Atmospheric parameters and elemental abundances of our selected  white dwarfs. The references for the metal abundances are \citet{Xu2014Planetesimals} for G29-38, \citet{Izquierdo2021MNRAS.501.4276I} for GD\,424 and \citet{Xu2019AJ....158..242X} for GD\,56.  \textit{Gaia} white dwarf parameters are from \citet{GentileFusillo2021}. These are derived from broadband photometry and parallax, so 3D effects on them are expected to be negligible. $T_{\mathrm{eff}} (\langle 3D \rangle)$ is the spatially and temporally averaged effective temperature of the CO$^{5}$BOLD simulations.}
    \label{tab:wd_abundances}

    \begin{tabular}{c|c|c|c}
    \hline
    WD & G29-38 & GD\,424 & GD\,56 \\
    \hline \hline
    Spectral type & DAZ & DBAZ & DAZ \\
    \hline
   Atmosphere type & H+Z & He+H+Z & H+Z \\
    \hline
    $\log g$ (Gaia) & $8.04 \pm 0.03$ & $8.20 \pm 0.05$ & $8.00 \pm 0.03$ \\ \hline
    $T_{\mathrm{eff}}$ (K) (Gaia) & $11528 \pm 206$ & $16414 \pm 510$ & $14904 \pm 303$ \\
    \hline
    $T_{\mathrm{eff}}$ (K) ($\langle 3D \rangle$) & 11521 & 16315 & 14905 \\ 
    \hline
    \multicolumn{4}{c}{$\log [n(X)/n(\mathrm{H\:for\:DAZ,\:He\:for\:DBAZ})]$} \\
    \hline
    H  & $\cdots$ & $-3.65$ & $\cdots$ \\
    C  & $-6.90$ & $\cdots$ & $\cdots$ \\
    N  & $<\!-5.7$ & $\cdots$ & $\cdots$ \\
    O  & $-5.00$ & $-4.59$ & $\cdots$ \\
    Na & $<\!-6.7$ & $<\!-6.5$ & $\cdots$ \\
    Mg & $-5.77$ & $-5.15$ & $-5.55$ \\
    Al & $<\!-6.1$ & $-6.30$ & $\cdots$ \\
    Si & $-5.60$ & $-5.29$ & $-5.69$ \\
    S  & $<\!-7.0$ & $\cdots$ & $\cdots$ \\
    Ca & $-6.58$ & $-6.15$ & $-6.86$ \\
    Ti & $-7.90$ & $-7.78$ & $\cdots$ \\
    Cr & $-7.51$ & $-7.19$ & $\cdots$ \\
    Mn & $<\!-7.2$ & $-7.64$ & $\cdots$\\
    Fe & $-5.90$ & $-5.53$ & $-5.44$ \\
    Ni & $<\!-7.3$ & $-6.93$ & $\cdots$ \\
    \hline
    \end{tabular}
\end{table}

We selected three well-studied, heavily metal-polluted, and relatively bright white dwarfs: G29-38, GD\,424, and GD\,56 (Table~\ref{tab:wd_abundances}). Their brightness ensures the availability of extensive, high-quality observations spanning the ultraviolet to the infrared, as well as comprehensive existing studies that have identified a large number of chemical elements. The large total metal abundances ($\sim$$10^{-5}$ relative to hydrogen or helium), compared to other metal polluted white dwarfs, ensure that many metal lines are present across the spectrum. At the same time, these heavily enriched white dwarf atmospheres have some similarities to extremely low-metallicity ($Z \sim 10^{-3} Z_\odot$) main-sequence stars, enabling a more direct comparison with existing 3D RHD studies of metal-poor main-sequence stars. Our goal is to model these three white dwarfs as accurately as possible, although we emphasise that our study is primarily differential, comparing the 1D MLT and 3D RHD convective models, so our main conclusions would remain valid if the adopted atmospheric parameters or abundances were revised slightly in the future.

G29-38 is the prototypical dusty white dwarf exhibiting infrared excess from a circumstellar debris disc with ongoing accretion \citep{Zuckerman1987, Reach2005ApJ...635L.161R, Cunningham2022}, marking the early discovery of planetary debris around white dwarfs. It has a hydrogen-dominated polluted atmosphere (DAZ) with well characterised metal abundances \citep{Xu2014Planetesimals}. G29-38 is also a known pulsator \citep{Kleinman_1998}, and pulsations could in principle increase the uncertainties on the atmospheric parameters and abundances. The effect of pulsations on its metal abundances has not been well explored so far. However, for Balmer lines, geometric cancellation across the stellar disc suppresses the observational signature of pulsations in time averaged spectra, so their impact is minor \citep{Fontaine2008PASP..120.1043F}. In the case of G29-38 metal abundances from \citet{Xu2014Planetesimals}, their minimum integrated exposure time of 1 999 s is longer than the dominant pulsation periods of 260 s to $\sim$ 1 400 s \citep{uzundag2023asteroseismologicalanalysispollutedzz}, suggesting a partial cancellation of pulsation effects. Given this, and the differential nature of our study (1D versus 3D), we neglect pulsations in the remainder of this work. GD\,424 is a helium-dominated polluted white dwarf (DBAZ) with detection and measurement of 10 unique photospheric metals, placing this white dwarf among those with the most detailed abundance profile measurements \citep{Izquierdo2021MNRAS.501.4276I}. GD\,56 is a DAZ white dwarf with evidence for ongoing accretion and infrared variability \citep{Swan2019, Rogers2020}, which also has well characterised photospheric abundances \citep{Xu2019AJ....158..242X}. Together, these white dwarfs span a range of atmospheric compositions and accretion environments, and occupy regimes in which photospheric convection is expected. All three objects were highlighted by \citet{Buchan2025} as cases of ongoing or recent accretion for which exo\-geo\-logical interpretations depend sensitively on the underlying white dwarf physics.

We performed 3D RHD simulations using CO$^5$BOLD. All simulated ``box-in-a-star" atmospheres are $150\,{\times}\,150\,{\times}\,150$ Cartesian $(x\,{\times}\,y\,{\times}\,z)$ grid cells. The physical size of the simulations are $(3.65\,{\times}\,3.65\,{\times}\,1.68)$ km$^3$ for G29-38, $(0.94\,{\times}\,0.94\,{\times}\,0.19)$ km$^3$ for GD\,424 and  $(7.45\,{\times}\,7.45\,{\times}\,4.17)$ km$^3$ for GD\,56. These include 5.9, 4.0 and 5.8 pressure scale heights between the top and bottom boundaries, respectively, ensuring stable convection.
All simulations include the  photosphere and the relevant regions of the atmosphere for line formation. The horizontal extent is selected to include of the order of $3 \times 3$  granules in the simulations. 

Different boundary conditions are applied depending on the depth of the convection zone. For G29-38 and GD\,424, which have relatively deep convection zones, we adopt open bottom boundaries, allowing convective flows to cross the lower boundary \citep{Tremblay2013PureH3D,Cukanovaite2019MLTHe}. The entropy of the inflowing material is adjusted to reproduce the observed effective temperature. In contrast, GD\,56 has a shallower convection zone fully contained within the computational domain due to the higher effective temperature. Therefore, a bottom boundary closed to mass flux (i.e. vanishing vertical velocity) is adopted, and the effective temperature is controlled through the input radiative flux at the same boundary. 

The top of the atmosphere box has an open boundary condition, which allows the flow of mass and radiation. 
Periodic boundary conditions are adopted for the four side boundaries. This assumes that the computational box represents a small, statistically representative patch of the surface. For each object, the equation-of-state (EOS) and opacity tables were constructed using observed hydrogen, helium and metal abundances as shown in Table~\ref{tab:wd_abundances}, neglecting upper limits. We use an updated version of the model atmosphere code of \citet{Koester2010} to compute the equation of state and opacity tables, following the same framework as in \citet{Cukanovaite2019MLTHe}. The input monochromatic opacity tables are binned into 10 opacity bins for CO$^5$BOLD calculations, following the same procedure as in \citet{Tremblay2013PureH3D} and \citet{Cukanovaite2018He3D}. The opacity bins are defined according to the Rosseland optical depth, $\tau_R$, corresponding to the layer where monochromatic optical depth satisfies $\tau_\nu = 1$. The adopted bin boundaries are located at $\log \tau_R =$ [99.0, 0.25, 0.00, $-0.25$, $-0.50$, $-1.00$, $-1.50$, $-2.00$, $-3.00$, $-4.00$, $-99.00$]. The opacity binning approach accounts for the wavelength dependence of radiative transfer while significantly reducing the computational cost compared to full radiative transfer in 3D RHD simulations.

In cool, convective white dwarfs, metal enrichment can modify the EOS through the contribution of additional free electrons, thereby affecting opacities and the atmospheric structure \citep{Cukanovaite2019MLTHe,Le_Bourdais_2025}. We treat these effects self-consistently in our model atmosphere calculations. In particular, \citet{Cukanovaite2019MLTHe} showed, using 3D CO$^5$BOLD simulations, that metals in helium-rich convective atmospheres can significantly alter the thermodynamic stratification and the relation between $T_{\rm eff}$ and inflowing entropy, leading to a substantially larger mixed mass within the convection zone compared to the pure H/He case. These effects are expected to be weaker in warm hydrogen-rich convective atmospheres due to the higher opacity of hydrogen.
 
The initial models are taken from the final snapshots of earlier CO$^5$BOLD simulations (9th and 12th rows in the Table~1 of \citealt{Tremblay2013Spectroscopic3D}, and 14th row in the Table~1 of \citealt{Cukanovaite2019MLTHe}), ensuring numerical stability and reducing the time it takes to reach equilibrium. After switching to the metal-enriched EOS and opacity tables, we adjust the bottom boundary condition (inflowing entropy or radiative flux) to get the desired $T_{\rm eff}$ from Table~\ref{tab:wd_abundances}. Since $T_{\rm eff}$ is not a direct input parameter, the mean effective temperature of a simulation, determined from the spatially and temporally averaged emergent bolometric flux, is only approximately equal to the observed \textit{Gaia} value listed in Table~1. In contrast, $\log g$ is fixed to the exact value derived from \textit{Gaia} and the mass-radius relation. Finally, we slightly adjust the ratio between the total mass and the physical size of the computational domain, if needed, to ensure that all relevant line-forming regions ($-6 \lesssim \log \tau_{\rm R} \lesssim 2$) are included within the simulation box.

We assess the convergence of each simulation by monitoring the temporal stability of $T_{\rm eff}$ from the emergent bolometric flux. A simulation is considered relaxed once $T_{\rm eff}$ exhibits no systematic temporal drift and its time-averaged value agrees with the observed flux within the \textit{Gaia} uncertainties in Table~\ref{tab:wd_abundances}.

\begin{figure}
    \centering
    \includegraphics[width=1.0\linewidth]{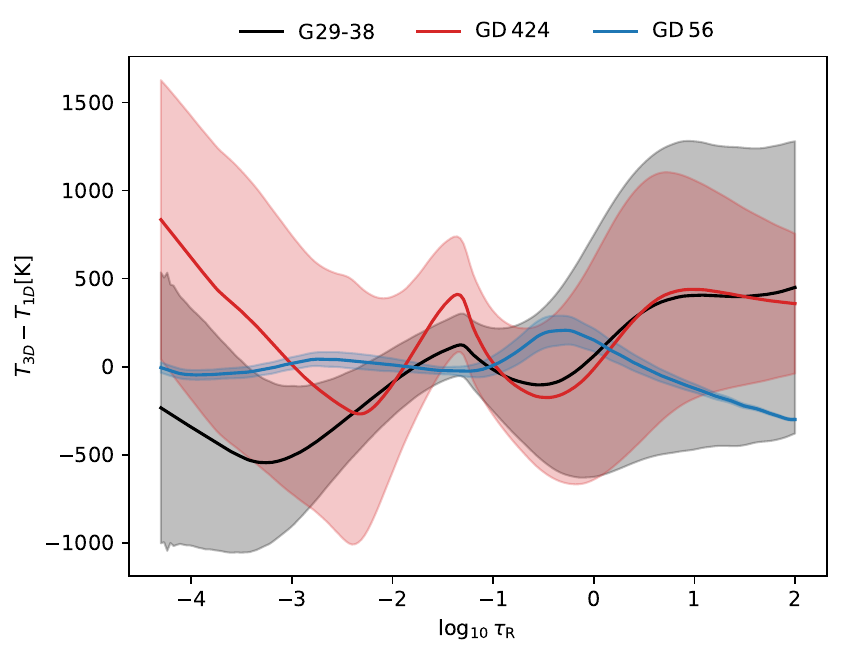}
    \caption{Difference between the $\langle {\rm 3D} \rangle$ and 1D atmospheric temperature structures as a function of the logarithm of the Rosseland optical depth for the three simulated white dwarfs. The shaded bands represent the 1$\sigma$ standard deviation of the 3D horizontal fluctuations.}
    \label{fig:3DTstructureDifference}
\end{figure}

\section{Line Equivalent Widths}\label{sec:3D Model Corrections to 1D Model Abundance}

We calculated model spectra using an updated version of the code described by \citet{Koester2010}, which also provided the basis for the EOS and opacity tables employed in our CO$^5$BOLD model atmosphere calculations (Section~\ref{sec:3D Model of Atmospheres}). The line list adopted for the spectral synthesis includes all relevant transitions associated with the detected metals listed in Table~\ref{tab:wd_abundances} as well as H and He lines, while elements with only upper limits or no detections were neglected.

We computed $\langle {\rm 3D} \rangle$ LTE spectra using atmospheric structures obtained by averaging the full 3D simulations over surfaces of constant optical depth. For comparison, we also calculated corresponding 1D LTE spectra adopting identical $T_{\rm eff}$, $\log g$, and metal abundances, but using 1D model atmospheres based on the MLT/$\alpha = 0.8$ formulation of the MLT. We further discuss the choices of the $\langle {\rm 3D} \rangle$ and LTE approximations in Section~\ref{sec:discussion}. 

\begin{figure}
    \centering
    \includegraphics[width=1.0\linewidth]{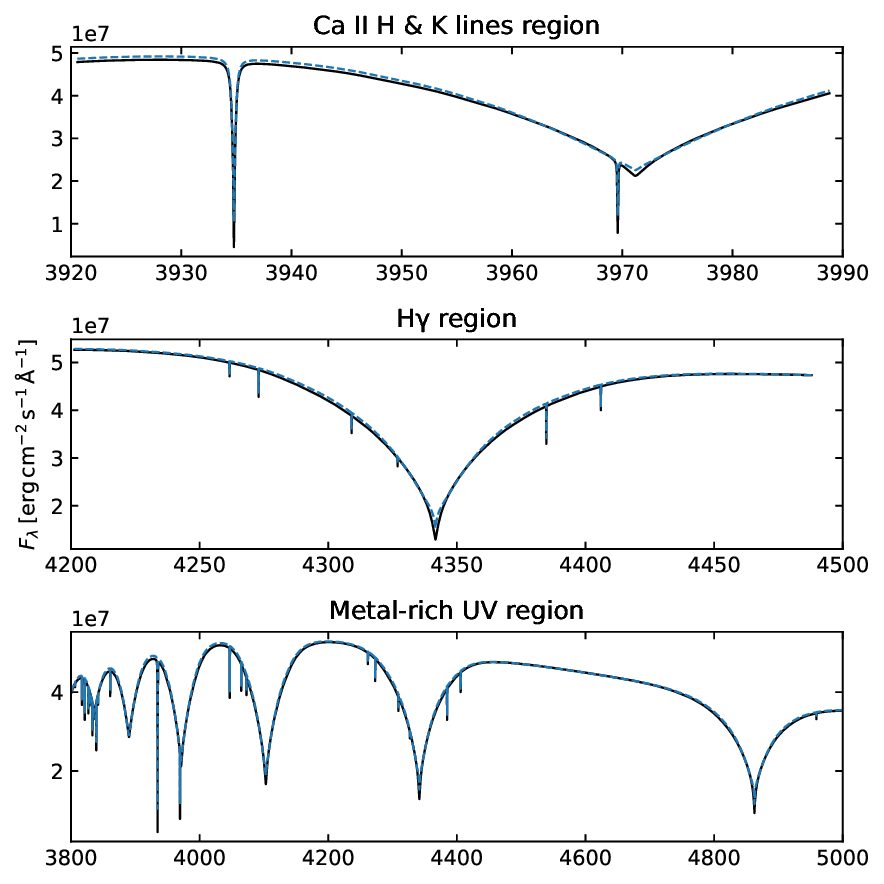}
    \caption{The comparison between $\langle {\rm 3D} \rangle$ and 1D LTE absolute fluxes for the white dwarf G29-38 for selected wavelength regions interpolated with PCHIP (Piecewise Cubic Hermite Interpolating Polynomial method). In the upper three panels, the black line is the $\langle {\rm 3D} \rangle$ spectrum and the blue dashed line is the 1D spectrum. 
    }
    \label{fig:3Dvs1Dspectra4G29-38}
\end{figure}

The combination of opacity binning, differences in the numerical schemes used in the CO$^5$BOLD and 1D model atmosphere calculations, and the non-linear effects involved in averaging the 3D structures over surfaces of constant optical depth implies that the $\langle {\rm 3D} \rangle$ spectra computed with the code of \citet{Koester2010} do not reproduce exactly the same absolute continuum fluxes as their 1D counterparts at the same nominal $T_{\rm eff}$ and $\log g$. However, the difference in total (bolometric) flux between the $\langle {\rm 3D} \rangle$ and 1D MLT models is typically $\sim$1\% (2.5\% in GD\,56), corresponding to a discrepancy of only 0.25\% (0.63\% in GD\,56) in effective temperature. Figure~\ref{fig:3DTstructureDifference} shows the difference between the atmospheric temperature profiles for the 1D and $\langle {\rm 3D} \rangle$ models. The figure demonstrates that there is no clear systematic offset between the $\langle {\rm 3D} \rangle$ and 1D temperature structures. Instead, the differences vary with atmospheric depth, likely reflecting genuine 3D effects, and average to approximately zero over the full atmosphere. Furthermore, a comparison between the $\langle {\rm 3D} \rangle$ and 1D spectra for G29-38 in Figure~\ref{fig:3Dvs1Dspectra4G29-38}, without continuum normalisation, illustrates that the differences in absolute flux are relatively small. Since the present work focuses on metal line profiles rather than continuum fluxes, subsequent comparisons are performed using metal lines normalised to a unity continuum.

\begin{figure}
    \centering
    \includegraphics[width=1.0\linewidth]{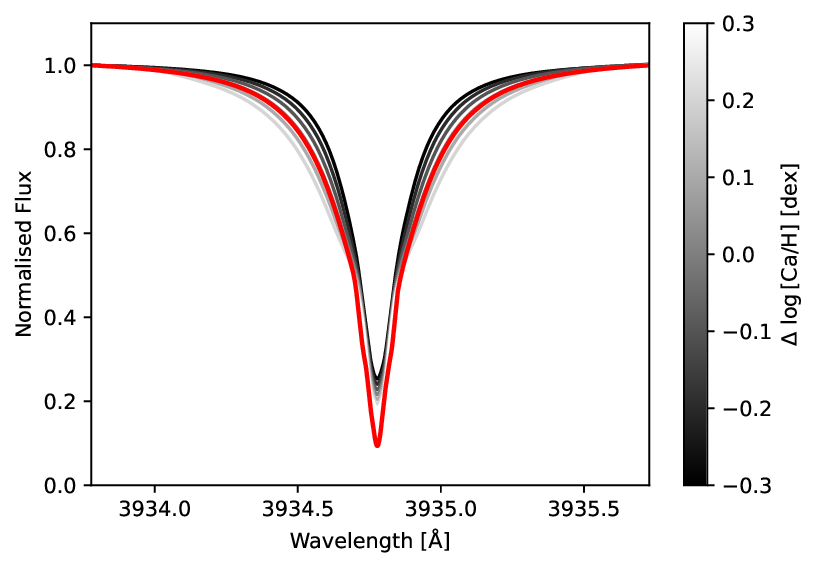}
    \caption{The normalised Ca\,{\sc ii} K line profile for G29-38 obtained from the $\langle {\rm 3D} \rangle$ LTE model spectrum is shown in red. For comparison, we display 1D spectra with $\log$ Ca/H abundances ranging from $-$0.3 to $+$0.3 dex relative to the nominal value of $-$6.58 (see Table~\ref{tab:wd_abundances}). The 1D profiles are shown in grey to black, with the abundance variation indicated by the colour bar on the right. These normalised line profiles are used to calculate model equivalent widths and infer the abundance corrections between 1D and $\langle {\rm 3D} \rangle$ models. 
    }
    \label{fig:normalized 3d to 1d spectra comparision}
\end{figure}

We quantify the differences between $\langle {\rm 3D} \rangle$ and 1D model spectra by comparing equivalent widths (EWs) and line depths for a large set of metal lines, selected from the input line list. For each transition, a wavelength window is defined to include the full line profile and adjacent continuum regions. Most lines that are retained for analysis are isolated, or blended with the same ionised state of the same element.  
In rare cases where weak blends are present, their respective contribution is estimated and subtracted when computing equivalent widths.

A total of 460 lines 
are processed using an automated pipeline for line selection, continuum normalisation, and EW measurement. The results are subsequently inspected visually, and problematic cases (e.g. severe blending, poorly defined continua, or saturated lines) are removed. 

For each metal species, we computed 1D grids of synthetic spectra by varying the abundances around the measured values listed in Table~\ref{tab:wd_abundances}. EWs were calculated for each model and compared directly with the corresponding $\langle {\rm 3D} \rangle$ EW for a given line.
An example for the Ca\,{\sc ii} K line in G29-38 is shown in Figure~\ref{fig:normalized 3d to 1d spectra comparision}. The comparison demonstrates that 3D effects modify both the line depth and the effective line broadening. However, the Ca\,{\sc ii} K feature is among the strongest metal lines observed in these stars. Given the more limited EWs of most other metal lines, together with the finite spectral resolution and signal-to-noise ratio of typical observations, it is generally difficult to constrain detailed line-profile variations such as changes in width or depth.

For the Ca\,{\sc ii} K line itself in G29-38, the equivalent width changes by only a small amount, corresponding to a characteristic (illustrative) 1D to $\langle {\rm 3D} \rangle$ abundance correction of 0.076 dex, 
when EWs are used as a proxy for abundance.
This correction is comparable to the typical observational and systematic uncertainties of 0.05--0.3 dex on measured metal abundances \citep{Hollands2018MNRAS.477...93H,Coutu2019ApJ...885...74C,Buchan2025}, suggesting that EW comparisons are sufficient to characterise the (small) magnitude of the $\langle {\rm 3D} \rangle$ effects.

In principle, a full determination of $\langle {\rm 3D} \rangle$ abundance corrections would require a simultaneous fit to all available metal lines from a given ionisation stage. In practice, however, such corrections are not straightforward to generalise, as they depend on the wavelength coverage, spectral resolution, and sensitivity (signal-to-noise ratio) of the observations. We therefore adopt EW matching as a practical approximation. In the following, we define the $\langle {\rm 3D} \rangle$ abundance correction for each line as the abundance offset required for the corresponding 1D spectrum to reproduce the EW measured from the $\langle {\rm 3D} \rangle$ spectrum.

\section{Discussion}\label{sec:discussion}
\subsection{Characteristic $\langle {\rm 3D} \rangle$ abundance corrections}

\begin{figure}
    \centering
    \includegraphics[width=1.0\linewidth]{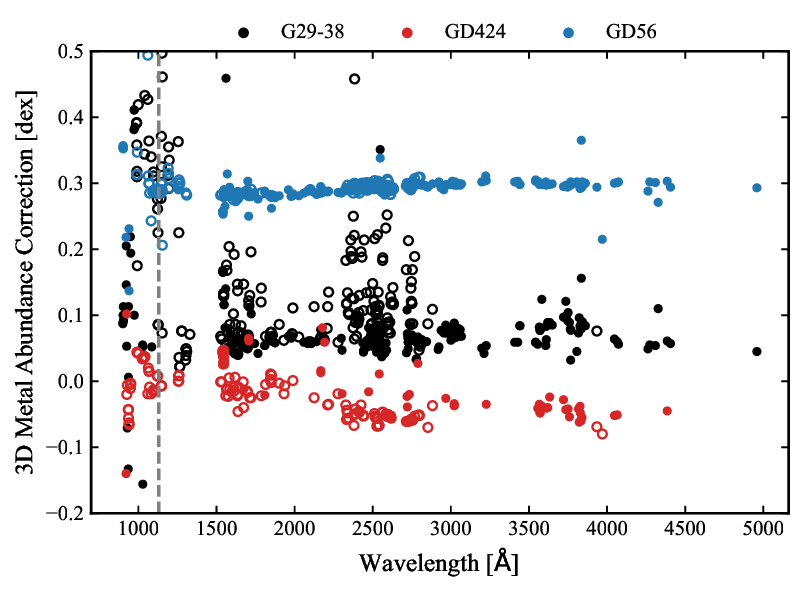}
    
    \caption{The $\langle {\rm 3D} \rangle$ metal abundance correction derived for each selected metal line as a function of wavelength, colour coded for the three analysed white dwarfs. The corrections are computed using the $\langle {\rm 3D} \rangle$ and 1D EW values following the procedure described in Section~\ref{sec:3D Model Corrections to 1D Model Abundance}. Open and filled circles represent lines with a minimum flux below and above 40\% of the normalised continuum, respectively.
    The vertical dashed grey line marks the approximate short-wavelength limit ($\approx$1130\,\AA) of typical Hubble Space Telescope (HST) Cosmic Origins Spectrograph (COS) observations \citep{Koester2014A&A...566A..34K}.
    }
    \label{fig:3Dcorrections2wavelength&Tdiference}
\end{figure}

The characteristic $\langle {\rm 3D} \rangle$ metal abundance corrections for all selected metal lines in the three simulated white dwarfs are presented in Figure~\ref{fig:3Dcorrections2wavelength&Tdiference}.  The corrections are computed following the procedure described in Section~\ref{sec:3D Model Corrections to 1D Model Abundance}, by matching the $\langle {\rm 3D} \rangle$ equivalent width to a grid of 1D equivalent widths calculated over a range of abundances.

\begin{figure}
    \centering
    \includegraphics[width=1.0\linewidth]{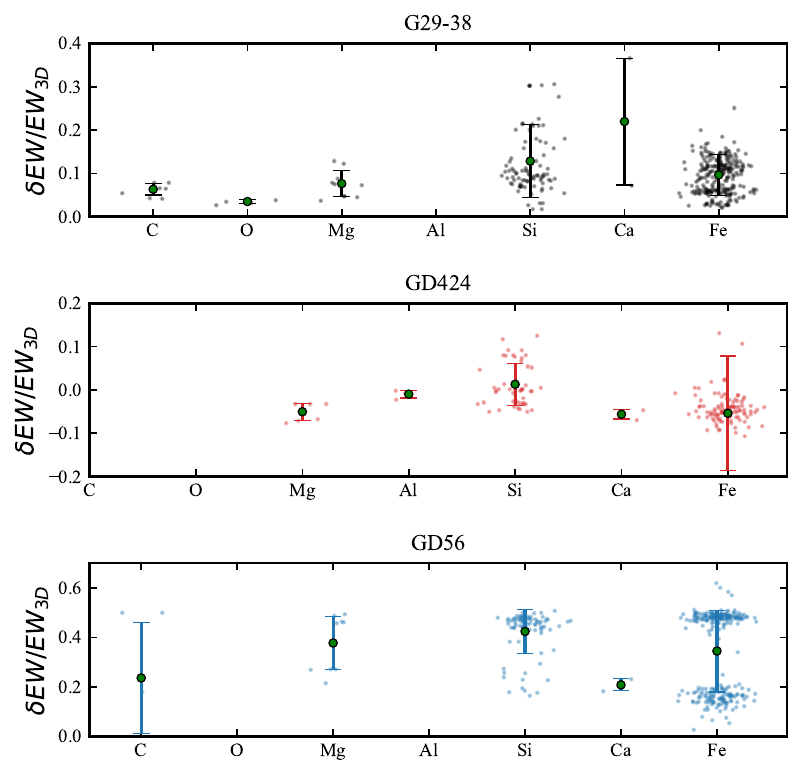}
    \caption{The relative change in equivalent width, EW$_{\langle {\rm 3D} \rangle} -$ EW$_{\rm 1D}$, for individual metal lines as a function of metal species, ordered by atomic mass. Lines at wavelengths shorter than 1130\,\AA, which are not covered by existing HST UV observations, are excluded. The central green dots represents the averaged relative equivalent width change over all the data points in one element. The error bars represent the standard deviation of these relative 3D corrections for each element.
    }
    \label{fig:3Dcorrections2elements}
\end{figure}

Figure~\ref{fig:3Dcorrections2elements} shows the corresponding EW variations for all processed lines in G29-38, GD\,424 and GD\,56, plotted for each metal species as a function of atomic mass. We find that, although some line-to-line, and to a lesser degree, element-to-element variations are present, the $\langle {\rm 3D} \rangle$ effects are primarily governed by four dominant factors:

(1) The underlying 3D thermodynamic effects on the temperature and pressure stratification have a direct impact on the inferred $\langle {\rm 3D} \rangle$ abundance corrections. The averaged $\langle {\rm 3D} \rangle$ corrections are about +0.1 dex for G29-38, 0.0 dex for GD\,424, and +0.3 dex for GD\,56. We find that most metal lines are formed in the region $-1 < \log \tau_{\rm R} < -0.5$, and that the amplitude of the $\langle {\rm 3D} \rangle$--1D temperature difference within this line-forming region correlates with the magnitude of the abundance corrections. In particular, the significantly larger corrections found for GD\,56 arise from two factors. First, the difference between the $\langle {\rm 3D} \rangle$ and 1D atmospheric temperature structures is considerably larger in the relevant atmospheric layers ($-1 < \log \tau_{\rm R} < -0.5$; Figure~\ref{fig:3DTstructureDifference}) compared to the two other white dwarfs. Second, GD\,56 exhibits a larger difference of 0.63\% in the 1D versus $\langle {\rm 3D} \rangle$ derived effective temperature, as derived from the integration of their full spectra (bolometric flux), compared to the other two white dwarfs, and as discussed in Section~\ref{sec:3D Model Corrections to 1D Model Abundance}. Although this difference is smaller than the typical uncertainties in spectroscopic analyses, it may partly contribute to the differences in the metal EWs.

(2) Certain wavelength regions exhibit systematically larger $\langle {\rm 3D} \rangle$ corrections, primarily because they coincide with enhanced continuum opacity, for example within the broad Balmer lines in the optical or the Lyman lines in the far-UV. A striking example is the Ca\,{\sc ii} H \& K doublet for G29-38 shown in the upper panel of Figure~\ref{fig:3Dcorrections2elements}. The Ca\,{\sc ii} H line is blended with the core region of H$\epsilon$, which implies a large continuum opacity and a formation region higher up in the atmosphere where 3D effects are stronger (see Figure~\ref{fig:3DTstructureDifference}). We note that many of the lines with a large continuum opacity fall at wavelengths shorter than $\approx$\,1130\,\AA, a spectral region for which observations are comparatively rare \citep{Koester2014A&A...566A..34K}.

(3) Strong metal lines formed over a broader range of atmospheric depths typically have larger $\langle {\rm 3D} \rangle$ abundance corrections. We flagged lines whose minimum flux falls below 40\% of the normalised continuum (open symbols in Figure~\ref{fig:3Dcorrections2wavelength&Tdiference}) and found that this criterion highlights most lines exhibiting larger-than-average $\langle {\rm 3D} \rangle$ abundance corrections for G29-38 and GD\;56. 
These strong lines generally form higher up in the atmosphere than weaker lines, typically over the range $\log \tau_{\mathrm{R}} \approx -3$ to $-1$. 

(4) For GD\,56, the bimodal distributions of Mg and Fe, as shown in the last panel of Figure~\ref{fig:3Dcorrections2elements},  correlate with different ionisation stages. For Fe, Fe\,I lines predominantly occupy the branch with larger relative EW differences, whereas Fe\,II lines form the lower branch. However, Fe\,I lines are also generally weaker than Fe\,II lines, and a clear line-strength dependence is present. The origin of this behaviour may be related to differences in line-formation depth and non-linear effects along the curve of growth, and requires further investigation.

Overall, our results indicate that $\langle {\rm 3D} \rangle$ abundance corrections in convective metal-polluted white dwarfs are strongly object-dependent. It is therefore not possible to derive a universal analytical or empirical correction. At the same time, the corrections are generally modest for both DAZ and DBAZ white dwarfs: G29-38 and GD\,424 exhibit typical absolute abundance corrections of only 0.0--0.1\,dex, with even smaller relative abundance corrections, below the commonly quoted observational uncertainties of 0.1--0.2\,dex. 
We therefore conclude that $\langle {\rm 3D} \rangle$ spectral analyses should rely on dedicated simulations tailored to each individual white dwarf atmosphere and applied on a case-by-case basis depending on the required accuracy of the abundance analysis.

\subsection{Validity of the $\langle {\rm 3D} \rangle$ approximation}
\label{sec:1.5D}

The $\langle {\rm 3D} \rangle$ spectra used for calculating the $\langle {\rm 3D} \rangle$ metal abundance corrections neglect horizontal inhomogeneities caused by convective granulation in 3D simulations \citep{Tremblay2011}.  
Due to the computationally expensive 3D radiative transfer calculations, we adopt the 1.5D approximation, in which 1D spectra are computed independently for multiple vertical columns extracted from the 3D simulation and subsequently averaged \citep{Tremblay2013Spectroscopic3D}. This approach provides an upper limit to the magnitude of 3D effects relative to $\langle {\rm 3D} \rangle$ spectra, since it neglects the effects of inclined light rays that would otherwise smooth horizontal temperature fluctuations. Using the 1.5D approach, we selected 10$\times$10 uniformly distributed columns from the CO$^5$BOLD box at the final time step, and extracted the corresponding temperature and pressure stratifications. 
The corresponding spectrum for each column was calculated using the same D. Koester code and underlying assumptions as for the $\langle {\rm 3D} \rangle$  spectra.
The resulting 1D column spectra are then averaged to produce the final 1.5D spectrum.

\begin{figure}
\centering

\includegraphics[width=\columnwidth]{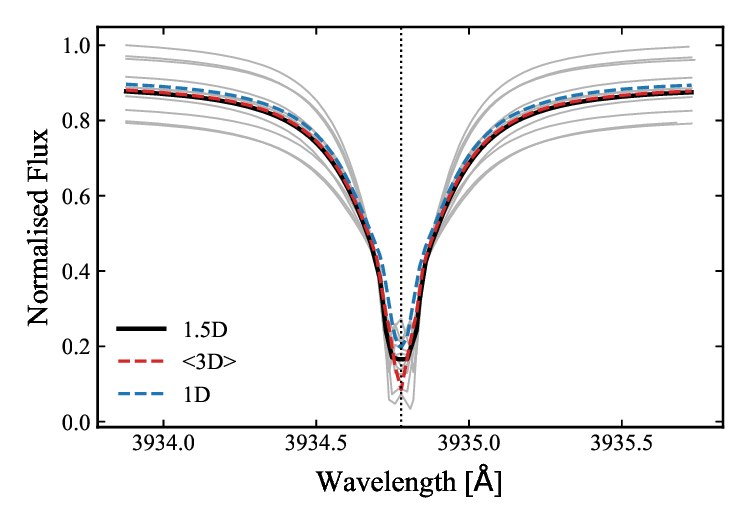}

\caption{The normalised Ca\,{\sc ii} K model line profile from G29-38, computed using different approximations. The flux is normalised according to the highest flux value for all the spectra in this wavelength region. The red dashed line is the $\langle {\rm 3D} \rangle$ spectrum and the blue dashed line is the 1D spectrum, both described in Section~\ref{sec:3D Model Corrections to 1D Model Abundance}. The solid black spectrum is the 1.5D average and the background grey spectra are randomly chosen spectra of 10 different columns from the 10$\times$10 columns that were used for the 1.5D average (see Section~\ref{sec:1.5D}). 
}
\label{fig:1.5D_CaIIK}
\end{figure}

The 1.5D and $\langle {\rm 3D} \rangle$ spectra of G29-38 for the Ca\,{\sc ii} K line are compared in Figure~\ref{fig:1.5D_CaIIK}. The 1.5D spectrum has an EW value that is only 1.27\% smaller than that of the $\langle {\rm 3D} \rangle$ spectrum. Similarly, small differences are found for most other lines, which suggests small effects from 3D granulation. Changes in EW from a more realistic full 3D calculation are expected to be even smaller than those derived from the 1.5D approximation. Combined with the already small  $\langle {\rm 3D} \rangle$ effects, this suggests that full 3D spectral synthesis can be ignored when studying white dwarf metal abundances. We therefore recommend the simplified $\langle {\rm 3D} \rangle$ spectral synthesis for most studies. 

We find weak emission peaks in the cores of the strongest metal lines, including the Mg\,{\sc ii} doublets and the Ca\,{\sc ii} H \& K lines, in the 1D columns treated under the 1.5D approximation (see Figure~\ref{fig:1.5D_CaIIK}). These features arise from relatively strong temperature inversions present in some granules in the upper atmosphere. As a result, the 1.5D spectra exhibit flatter line cores compared to both the $\langle \mathrm{3D} \rangle$ and 1D spectra, where such horizontal fluctuations are either averaged out or absent. Such temperature inversions may be relevant for interpreting high-resolution line-core observations \citep{Klein2020}, although their impact on equivalent widths and inferred metal abundances remains small. Because these line cores form in the upper atmosphere (i.e. chromosphere), where conditions are particularly sensitive to top convective overshoot, the adopted upper boundary conditions, and the choice of minimum optical depth, and because their detailed modelling requires full 3D radiative transfer, we do not attempt to predict their exact shape in this work.

\subsection{Validity of the LTE approximation}
\label{sec:NLTE}

\begin{figure}
\centering

\includegraphics[width=\columnwidth]{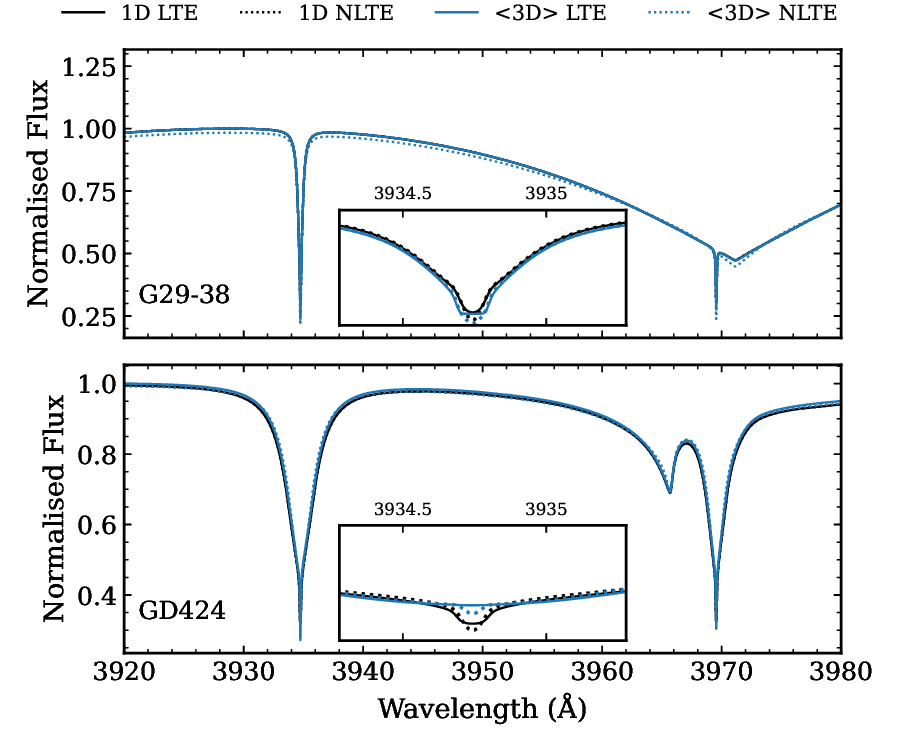}

\caption{
Comparison between LTE and NLTE model spectra for the Ca\,{\sc ii} H and K lines calculated using the TLUSTY/SYNSPEC spectral synthesis code for G29-38 and GD\,424. Black and blue lines denote the 1D and $\langle {\rm 3D} \rangle$ spectra, respectively, while solid and dashed lines correspond to NLTE and LTE calculations. The sub-panels zoom on the core of the Ca\,{\sc ii} K line.
}
\label{fig:NLTE_CaIIdoublet}
\end{figure}

To assess the impact of NLTE effects on metal abundances of cool, polluted, convective-atmosphere white dwarfs, we computed both 1D NLTE  and $\langle {\rm 3D} \rangle$ NLTE spectra for comparison with LTE using TLUSTY/SYNSPEC \citep{Hubney1995ApJ...439..875H, hubeny2017briefintroductoryguidetlusty}. In all cases we have only re-done the calculations of NLTE departure coefficients and performed the spectral synthesis on fixed temperature and pressure stratifications derived in the previous sections. NLTE line synthesis requires species-specific departure coefficients, and we began our analysis with calcium. The resulting spectra for the Ca\,{\sc ii} H and K lines are shown in Fig.~\ref{fig:NLTE_CaIIdoublet} for G29-38 and GD\,424. 

We find that the 1D and $\langle {\rm 3D} \rangle$ NLTE spectra are nearly indistinguishable from their LTE counterparts across the Ca\,{\sc ii} H and K lines, both in the line cores and wings. For instance, the EW of the Ca\,{\sc ii} K line for G29-38 is 1.18\% lower in $\langle {\rm 3D} \rangle$ NLTE compared to $\langle {\rm 3D} \rangle$ LTE. This suggests that NLTE effects introduce only negligible changes to the metal line widths, depths and EWs for the selected white dwarfs. Hence, we did not calculate NLTE spectra for other metal species. NLTE effects may still be relevant for precise metal line radial velocity fitting.

This behaviour can be understood from the relatively high densities in the atmospheres of white dwarfs due to their high gravity, where collisional processes tend to dominate over radiative transitions, driving the level populations closer to local thermodynamic equilibrium. As a result, departures from LTE are suppressed, lines are overall broader, and both LTE and NLTE calculations yield very similar spectra, unlike main-sequence and giant stars \citep{Lagae2025}. Despite the high gravity, other line cores can remain significantly affected by NLTE effects, for example H$\alpha$ that is formed high in the atmosphere \citep{Koester1998A&A...338..612K,Kilic2021MNRAS.502.4972K}. Furthermore, in this work we combine 1D NLTE and $\langle {\rm 3D} \rangle$ effects independently, which is only an approximation for full 3D NLTE spectral calculations. Our results give an order of magnitude estimate for more correct 3D NLTE corrections, which should be investigated in future work.

\section{Conclusion}\label{sec: Conclusion}

Our study of 3D convective effects on chemical abundance determinations in metal-polluted white dwarf atmospheres shows that the magnitude of the 3D correction relative to 1D MLT models varies between objects. For the three white dwarfs analysed, G29-38, GD\,424, and GD\,56, we found 3D abundance corrections of approximately +0.1 dex, 0.0 dex, and +0.3 dex, respectively. While G29-38 and GD\,56 have atmospheres that are hydrogen-dominated and GD\,424 is helium-dominated, we do not identify a clear systematic dependence of the 3D abundance corrections on atmospheric composition. A larger sample spanning a wider range of atmospheric parameters, as well as metal enrichment level, will be required to determine whether such a trend exists. Instead, the magnitude of the correction appears to be object-dependent
, indicating that accurate abundance determinations for individual white dwarfs require dedicated modelling.

We propose two main reasons for why 3D effects on metal lines in white dwarfs are generally less significant than the well-known 3D effects on hydrogen Balmer lines \citep{Tremblay2013Spectroscopic3D}. On the one hand, the determination of $T_{\rm eff}$ and $\log g$ is highly sensitive to the detailed shapes of the broad Balmer lines, where hydrogen is the dominant atmospheric constituent. In contrast, the abundances of trace metals in white dwarfs depend primarily on the overall equivalent widths of the metal lines rather than on subtle line profile variations, at least for the warmer objects considered here. On the other hand, most geological inferences from polluted white dwarfs rely on relative metal abundance ratios rather than absolute abundances. Across different metal lines, we find that 3D corrections are broadly consistent, with only minor line-to-line variations. For the commonly detected species considered in this work, these differences are small and do not significantly affect relative abundance determinations.

We emphasise, however, that 3D effects in metal-polluted white dwarfs fall into four distinct categories: (1) changes to the inferred metal abundances, which are the focus of the present work; (2) changes to the derived atmospheric parameters $T_{\rm eff}$ and $\log g$ \citep{Tremblay2013Spectroscopic3D,Cukanovaite2021}; (3) changes to the depth of the convection zone \citep{Tremblay2015MLTCalibration,Cukanovaite2019MLTHe}; 
and (4) changes to metal diffusion timescales caused by convective overshoot \citep{Cunningham2019,Buchan2025}.
While this study focuses on the first category, the latter three effects can be large, and are also important for a complete interpretation of metal enriched white dwarf atmospheres. We also investigated NLTE effects on metal lines for convective white dwarfs and find that the impact on equivalent widths is small. Although the reference metal abundances adopted for the three studied white dwarfs may be revised as new data or tighter constraints on $T_{\rm eff}$ and $\log g$ become available, our results demonstrate how 3D corrections can be applied to observed 1D abundances, and the approach can be readily reused in future work.

\section*{Acknowledgements}

We thank Matthias Steffen, Hans-Günter Ludwig and Odette Toloza for helpful discussions. P.-E.T. received funding from the European
Research Council under the European Union’s Horizon 2020 research and innovation programme number 101002408 (MOS100PC). T.C. was supported by NASA through the NASA Hubble Fellowship grant HST-HF2-51527.001-A awarded by the Space Telescope Science Institute, which is operated by the Association of Universities for Research in Astronomy, Inc., for NASA, under contract NAS5-26555. AB acknowledges a Warwick Astrophysics prize postdoctoral fellowship made possible thanks to a generous philanthropic donation.

\section*{Data Availability}

The data underlying this article will be shared on reasonable request to the corresponding author.




\bibliographystyle{mnras}
\bibliography{reference} 








\bsp	
\label{lastpage}
\end{document}